\documentclass[11pt,a4paper]{article}
\usepackage[T1]{fontenc}
\usepackage{lmodern}
\usepackage[margin=26mm]{geometry}
\usepackage{amsmath,amssymb,amsthm,mathtools}
\usepackage{microtype}
\usepackage{tikz}
\usepackage[hidelinks]{hyperref}
\hypersetup{pdftitle={Absence of Finite-Range Additive Conserved Quantities in the Three-Dimensional Ising Transfer Matrix: A Lorentz-Geometric Approach},pdfdisplaydoctitle=true}
\numberwithin{equation}{section}
\newtheorem{theorem}{Theorem}
\newtheorem{lemma}[theorem]{Lemma}
\newtheorem{proposition}[theorem]{Proposition}
\newtheorem*{vertical}{Proposition}
\newtheorem{corollary}[theorem]{Corollary}
\theoremstyle{definition}
\newtheorem{remark}[theorem]{Remark}
\newcommand{\ad}{\operatorname{ad}}
\newcommand{\Ad}{\operatorname{Ad}}
\newcommand{\tr}{\operatorname{tr}}
\newcommand{\id}{\mathbf 1}
\newcommand{\Z}{\mathbb Z}
\newcommand{\C}{\mathbb C}
\newcommand{\F}{\mathbb F}
\newcommand{\Q}{\mathbb Q}
\newcommand{\cV}{\mathcal V}
\newcommand{\cW}{\mathcal W}
\newcommand{\cE}{\mathcal E}
\newcommand{\cH}{\mathcal H}
\newcommand{\cL}{\mathcal L}
\newcommand{\cR}{\mathcal R}
\newcommand{\loc}{\mathrm{loc}}
\newcommand{\ii}{\mathrm i}
\newcommand{\Mat}{\operatorname{End}}
\newcommand{\gateclass}{\mathfrak{G}}
\newcommand{\Exp}{\operatorname{Exp}}
\title{Absence of Finite-Range Additive Conserved Quantities in the Three-Dimensional Ising Transfer Matrix: A Lorentz-Geometric Approach}
\author{Z. C. Tu\\
\small School of Physics and Astronomy, Beijing Normal University, Beijing 100875, China} 
\date{Dec. 19, 2026}
\begin{document}
\maketitle
\begin{abstract}
We prove that, for the zero-field nearest-neighbor Ising model on the simple cubic lattice at all finite strictly positive couplings, the adjoint action of the standard layer transfer matrix has no nonscalar finite-range additive eigenoperator. The Pauli coefficients may vary arbitrarily with position. Exact hyperbolic conjugation and two tensor-space intersections reduce the maximal-width terms to two boundary channels. A maximality argument then produces a nonzero Fourier coefficient on a strictly larger boundary, even when some local fields can vanish. The result passes to periodic layers with an explicit size bound. On each sufficiently large layer, the invertible circuits of prescribed depth and range that commute with the transfer matrix form only finitely many classes modulo scalars. Every connected continuous family of such circuits has constant projective class, even when the decompositions vary discontinuously. For local two-layer weights the physical transfer matrix is isolated modulo scalars among commuting deformations. Global spin reversal gives a second isolated class. Varying only the real vertical coupling gives exactly these two commuting matrices in our fixed normalization. We also obtain a circuit depth bound for real powers. A Clifford-point calculation independently excludes translation-invariant finite-range conserved densities at generic isotropic couplings. The results concern the fixed spin representation and leave nonlocal and auxiliary-space constructions open.
\end{abstract}


\section{Introduction}
Which local operators commute with the layer transfer matrix of the three-dimensional Ising model? The algebra of transfer matrices plays a central role in the solution of the planar model by Onsager and Kaufman \cite{onsager,kaufman}. For the simple cubic lattice, Niedzi\'o\l ka and Wojtkiewicz studied the signs in a proposed bilinear Grassmann representation \cite{niedz}, and Talalaev constructed a weight matrix satisfying a twisted tetrahedron equation \cite{talalaev}. These constructions address particular representations of the weights. The question here concerns the commutant on the original space of layer spins.

For quantum spin Hamiltonians, Chiba proved absence results for the mixed-field Ising chain \cite{chiba1} and for higher-dimensional quantum Ising models \cite{chiba2}. In the latter setting just one coordinate length of each support needs to be restricted. Shiraishi and Tasaki established related results for higher-dimensional XY and XYZ models \cite{shiraishi}. We bound both transverse spans but allow arbitrary position-dependent coefficients. There is also a difference in the equation to be solved. The classical transfer matrix is a finite product of noncommuting exponentials. A commutator with the sum of their exponents describes only the first-order limit of a small step. In fact, we show that the exact Hermitian logarithm cannot have uniformly bounded additive range.

Discrete-time dynamics gives a second point of comparison. The two-dimensional kicked quantum Ising model \cite{pineda} also alternates bond and on-site operations. For one-dimensional dual-unitary circuits, Holden-Dye, Masanes and Pal related local conserved densities to propagating operators \cite{holden}. At real positive classical couplings the gates here are invertible and nonunitary. A single Pauli string typically branches under conjugation, and a proposed conservation law may involve cancellations between many strings. We handle all terms with the same set of flipped spins at once.

Our main result excludes every nonscalar finite-range additive eigenoperator, at any complex eigenvalue, for all finite strictly positive couplings including the isotropic point. The proof uses diagonal layers of the transverse square lattice. Each finite nonempty subset of such a layer has strictly more forward neighbors than sites. To exploit this growth we first determine the entire dependence on the two exterior layers. Maximizing the number of sites at one end of a widest support then permits all spins at that end to be aligned without losing a selected incoming coefficient. This yields a larger outgoing boundary with a provably nonzero coefficient. No high-temperature expansion, Hermiticity, connectedness of the support or symmetry of the operator is required.

Two consequences concern continuous commuting families on a fixed spin space. For bounded-depth invertible local circuits, the local logarithmic derivative along smooth paths combines with semialgebraic cell decomposition to give finiteness modulo scalars at fixed size, depth and range. For local scalar weights on two consecutive layers, the linearized commutation equation is injective after a normalization. We turn this into isolation of the matrix itself, accounting for all branches of the complex logarithm. In both applications continuity is required only of the matrix family. In Section~\ref{sec:weights} we also determine precisely which real changes of the vertical coupling preserve commutation. The two solutions are related by global spin reversal.

We also give an independent calculation at an isotropic complex Clifford point. The Laurent-polynomial description of Clifford quantum cellular automata (CQCA) and the use of Pauli orbits to study locality are well established \cite{svw,guetschow,zimboras}. Related work concerns operator evolution in Hadamard lattices \cite{claeys} and thermalization in soliton-free Clifford dynamics \cite{kapustin}. Our calculation identifies the relevant two-variable polynomial for this transfer matrix and gives a Newton-polygon obstruction and a support-growth law. Section~\ref{sec:discussion} discusses how the operator results relate to recent work on the analytic properties of the three-dimensional Ising pressure.

Section~\ref{sec:setup} states the main theorem. Sections~\ref{sec:lorentz} and \ref{sec:proof} prove it. Section~\ref{sec:implications} treats commuting families and a lower-dimensional control. Section~\ref{sec:clifford} and Appendix~\ref{app:arithmetic} give the Clifford and specialization arguments.

\section{Model and main result}\label{sec:setup}
Consider the zero-field ferromagnetic model on the simple cubic lattice. On a square transverse torus $\Lambda_L=(\Z/L\Z)^2$ the layer spin space is $\cH_L=(\C^2)^{\otimes\Lambda_L}$. For an invertible matrix $U$ we use $\Ad_U(Q)=UQU^{-1}$. Denote by $X_i,Y_i,Z_i$ the Pauli matrices at site $i$, and set
\begin{align}
 A&=\sum_{i\in\Lambda_L}X_i,\label{eq:bondsum} & B_x&=\sum_{i\in\Lambda_L}Z_iZ_{i+e_x}, & B_y&=\sum_{i\in\Lambda_L}Z_iZ_{i+e_y},\\
 B&=K_x B_x+K_y B_y, & h&=K_z^*=\operatorname{arctanh}(e^{-2K_z}).\label{eq:B}
\end{align}
In Sections~2--5 we fix $0<K_x,K_y,K_z<\infty$ for the reference matrix, so $0<h<\infty$, except in the chain comparison of Section~\ref{sec:chain}. We omit a positive scalar normalization and use the standard symmetric transfer matrix
\begin{equation}\label{eq:T}
 T_L=e^{B/2}e^{hA}e^{B/2}.
\end{equation}
Indeed, the single-site vertical matrix with entries $e^{K_z\sigma\tau}$ is $(2\sinh 2K_z)^{1/2}e^{hX}$, and the in-plane weights can be divided symmetrically between consecutive layers. Thus the omitted scalar is $(2\sinh 2K_z)^{L^2/2}$ and cannot affect a conjugation or commutation equation.

\subsection{Finite-range additive operators}
For finite subsets $D,E\subset\Z^2$, write $X_D=\prod_{i\in D}X_i$, $Z_E=\prod_{i\in E}Z_i$, and use the (not necessarily Hermitian) Pauli basis $P(D,E)=X_DZ_E$. The exact support is $D\cup E$. For a finite nonempty set $S$, let $r(S)$ be the maximum of its two coordinate spans, where each span is the difference between the largest and smallest coordinates. Define the position-resolved formal additive space
\begin{equation}\label{eq:nonuniformspace}
 \cW_r=\left\{c\id+\sum_{\substack{D,E\subset\Z^2\ \mathrm{finite}\\0<|D\cup E|,\ r(D\cup E)\le r}}q_{D,E}X_DZ_E\right\},\qquad
 \cW_{\loc}=\bigcup_{r\ge0}\cW_r .
\end{equation}
The coefficients are arbitrary complex numbers, with no periodicity or bound on their magnitudes. Each pair $(D,E)$ labels one positioned string. The scalar direction is a single formal identity. The space is used coefficientwise, with no convergence requirement. Indeed, for a conjugation of propagation radius $\rho$, fix a nonidentity output and one site $i$ of its support. Any contributing input of span at most $r$ meets the $\rho$-neighborhood of $i$ and hence lies in the $(r+\rho)$-neighborhood of $i$ in the maximum norm. There are finitely many such strings. Each nonidentity string is traceless on a finite box containing the gates needed for its conjugation, so its image has zero identity coefficient. These observations apply to the inverse layers as well. No multiplication of two infinite additive sums is needed.

The translation-invariant version $\cV_r$ consists of finite linear combinations of formal orbit sums
\begin{equation}\label{eq:orbitsum}
 [P]=\sum_{a\in\Z^2}\tau_a(P),
\end{equation}
with representative support of span at most $r$. The symbol $[\id]$ denotes a constant-density direction. On a torus it evaluates to $L^2\id$. Nonidentity orbit sums embed into $\cW_r$ by assigning the same coefficient to all translates. The scalar direction can be identified separately with the formal identity. We retain $\cV_{\loc}=\bigcup_r\cV_r$ for the independent Clifford calculation. Unlike $\cW_r$, $\cV_r$ is finite dimensional.

\begin{theorem}[Position-resolved finite-range rigidity]\label{thm:main}
For $0<K_x,K_y,K_z<\infty$, let $\alpha$ be the induced adjoint map of the transfer matrix \eqref{eq:T} on $\cW_{\loc}$. If $Q\ne0$ and
\begin{equation}\label{eq:eigen}
 \alpha(Q)=\lambda Q,\qquad \lambda\in\C,
\end{equation}
then $Q=c\id$ and $\lambda=1$. In particular,
\begin{equation}\label{eq:main}
 \ker(\alpha-I)\cap\cW_{\loc}=\C\id.
\end{equation}
The theorem includes the fully isotropic model, every translation or momentum sector, and arbitrary spatially nonuniform finite-range coefficients. It does not impose any internal symmetry on $Q$.
\end{theorem}

The additive-space restriction is essential. Global spin reversal $\prod_{i\in\Lambda_L}X_i$ commutes with $T_L$ but is not a uniformly finite-range additive operator. Arbitrary spectral functions of $T_L$ are likewise not excluded unless they have the specified finite-range form.

\begin{corollary}[Finite periodic layers, without translation invariance]\label{cor:torus}
Fix a nonnegative integer $r$ and suppose $L>2(r+4)$. A linear combination of Pauli strings on $\Lambda_L$, each admitting a lift of its support into a box of coordinate spans at most $r$, cannot be a nonscalar eigenoperator of $\Ad_{T_L}$. Its coefficients may vary arbitrarily with position and with $L$.
\end{corollary}
\begin{proof}[Reduction of the finite-volume claim]
For $s\le r+4$, let $\iota_s$ lift each nonidentity torus string of span at most $s$ to the formal sum of all its positioned lifts of span at most $s$, each with the original coefficient. Lift the identity once. Indeed, fixing the lift of one labelled site determines the other sites by their relative coordinates in $[-s,s]$, since $2s<L$. Thus the lifts form one orbit under $L\Z^2$, without repetitions. This proves injectivity and consistency for nested span bounds.

Conjugation by each half of the bond layer in \eqref{eq:T} enlarges each coordinate span by at most two. Only edges meeting the input support need to be used, since the bond gates commute. The on-site layer preserves exact support. Starting with one lifted input, the entire calculation therefore takes place in a box of spans at most $r+4$ which projects injectively, with the same relevant gates and coefficients as on the torus. In particular the expansion of this single input projects to its torus expansion.

Conversely, fix a nonidentity output on the torus and one particular short lift of it. For each contributing torus input start with any one short lift. The preceding calculation produces a lift of the output, unique in that box. There is exactly one common period translation carrying it to the prescribed output lift, as is seen by aligning one labelled output site. Translating the input by this same period counts the contribution exactly once. Tracelessness separates the scalar component. Consequently
\[
 \alpha\iota_r(Q_L)=\iota_{r+4}(\Ad_{T_L}Q_L).
\]
For an eigenoperator the right side is $\lambda\iota_r(Q_L)$. Theorem~\ref{thm:main} and injectivity prove the claim, without averaging over positions.
\end{proof}

\section{Exact Lorentz propagation and flip sectors}\label{sec:lorentz}
\subsection{Two-step form}
Conjugation by $S=e^{B/2}$ yields
\begin{equation}\label{eq:hatT}
 \widehat T=S^{-1}TS=e^{hA}e^B,\qquad \widehat Q=S^{-1}QS.
\end{equation}
The notation on the right is understood coefficientwise as in \eqref{eq:nonuniformspace}. The factors of $e^{B/2}$ commute, and only edges touching a flip site can change a monomial. Hence $\Ad_S$ and its inverse preserve finite range, increasing the coordinate span by at most two. It suffices to prove Theorem~\ref{thm:main} for the two-step map. Below $Q$ denotes the transformed operator. Define
\begin{equation}\label{eq:EV}
 \cE=e^{\ad_B},\qquad \cL=e^{-h\ad_A},\qquad \ad_H(P)=[H,P].
\end{equation}
The eigenvalue equation becomes exactly
\begin{equation}\label{eq:balance}
 \cE Q=\lambda\cL Q.
\end{equation}
Here $\lambda\ne0$ because the adjoint map is invertible.

\subsection{Hyperbolic conjugation}
If $P^2=\id$ and $PR=-RP$, then
\begin{equation}\label{eq:hyperbolic}
 e^{aP}Re^{-aP}=\cosh(2a)R+\sinh(2a)PR.
\end{equation}
Thus on the two-dimensional operator plane spanned by $(R,PR)$ the conjugation is the hyperbolic matrix with diagonal entries $\cosh(2a)$ and off-diagonal entries $\sinh(2a)$. It preserves the form $\mathrm{diag}(1,-1)$ on coefficient vectors. We call this hyperbolic action on Pauli coefficients Lorentz propagation. When $P$ and $R$ commute the action is the identity. In particular, with $c=\cosh(2h)$ and $s=\sinh(2h)$,
\begin{equation}\label{eq:onsite}
 \cL Z_i=cZ_i-sX_iZ_i,\qquad \cL^{-1}Z_i=cZ_i+sX_iZ_i.
\end{equation}
The on-site map preserves the traceless single-site space $\operatorname{span}\{X_i,Z_i,X_iZ_i\}$ and is invertible on it. Consequently $\cL$ and $\cL^{-1}$ preserve each subspace of monomials of a prescribed exact support, without mixing different positioned supports.

\subsection{Fixed flip set}
For each actual nonempty finite flip set $D$, all terms of $Q$ with that flip set have the unique form $X_D F_D(Z)$, where $F_D$ is a finite polynomial in commuting variables $Z_i$ with $Z_i^2=1$. It is equivalently a function of finitely many independent signs $z_i=\pm1$. We use ordinary Fourier--Walsh coefficients, denoted $[Z_E]F_D$ for the coefficient of $Z_E$ in $F_D$. The uniform range bound makes $F_D$ a finite polynomial even when infinitely many other flip sets occur. The purely diagonal sector $D=\varnothing$ is treated directly by its positioned Pauli coefficients.

Define the weighted cut of $D$ by
\begin{equation}\label{eq:cut}
 C_D(Z)=\sum_{\langle i,j\rangle:\, |\{i,j\}\cap D|=1} K_{ij}Z_iZ_j,
 \qquad K_{ij}=K_x\ \text{or}\ K_y.
\end{equation}
Moving $X_D$ across the diagonal exponential flips the sign of precisely the cut edges. Hence
\begin{equation}\label{eq:exactcut}
 \cE(X_D F_D)=X_D e^{-2C_D}F_D.
\end{equation}
In particular $\cE$ never mixes different positioned flip sets. Equation \eqref{eq:exactcut} sums all Pauli branches of the horizontal conjugation, including all cancellations, within that sector. This exact multiplication is the principal algebraic ingredient in the real-coupling proof.

\section{Diagonal boundary geometry and proof of Theorem~\ref{thm:main}}\label{sec:proof}
\subsection{A geometric lemma and two maximality measures}
Let $u(i)=i_x+i_y$. For a finite nonempty set $S$, write
\begin{equation}
 d(S)=\max_{i\in S}u(i)-\min_{i\in S}u(i),\quad
 S_- = \{i\in S:u(i)=\min_S u\},\quad
 S_+ = \{i\in S:u(i)=\max_S u\}.
\end{equation}
These are invariant under common translations (up to translating the sets). The following elementary fact distinguishes a square transverse layer from a chain.
\begin{lemma}[Strict diagonal-neighborhood growth]\label{lem:geometry}
For any nonempty finite set $J$ on one diagonal layer $u=b$, let $N^+(J)=(J+e_x)\cup(J+e_y)$. Then
\begin{equation}\label{eq:expand}
 |N^+(J)|\geq |J|+1.
\end{equation}
Moreover $N^+(J)$ contains a site with exactly one neighbor in $J$. The analogous statements hold for $N^-(J)$.
\end{lemma}
\begin{proof}
Identify a diagonal layer with $\Z$ by the $x$ coordinate. The image of $N^+(J)$ is $I\cup(I+1)$ for a finite nonempty integer set $I$. Its rightmost point belongs only to $I+1$, and is outside $I$. This proves both assertions. Reflection gives the other direction.
\end{proof}

\begin{figure}[htbp]
\centering
\begin{tikzpicture}[x=1cm,y=1cm, every node/.style={font=\small}]
 \foreach \i in {0,...,5}{\draw[gray!22] (\i,0)--(\i,4);}
 \foreach \j in {0,...,4}{\draw[gray!22] (0,\j)--(5,\j);}
 \draw[blue!60!black,dashed] (0,4)--(4,0);
 \draw[red!70!black,dashed] (1,4)--(5,0);
 \foreach \i/\j in {1/3,2/2,3/1}{
  \draw[gray!75,thick] (\i,\j)--++(1,0);
  \draw[gray!75,thick] (\i,\j)--++(0,1);
  \fill[blue!70!black] (\i,\j) circle(3pt);
 }
 \foreach \i/\j in {1/4,2/3,3/2,4/1}{\fill[red!75!black] (\i,\j) circle(3pt);}
 \node[blue!60!black,anchor=west] at (5.5,3.35){$J$: $3$ sites};
 \node[red!70!black,anchor=west] at (5.5,2.75){$N^+(J)$: $4$ sites};
 \draw[->,thick] (5.6,0.6)--++(0.7,0.7) node[above right]{$u$};
\end{tikzpicture}
\caption{Strict expansion of the forward neighborhood of a finite diagonal-layer set. The outermost new sites have unique predecessors. Intermediate sites may have two predecessors. Their fields can vanish for some spin configurations.}\label{fig:geometry}
\end{figure}
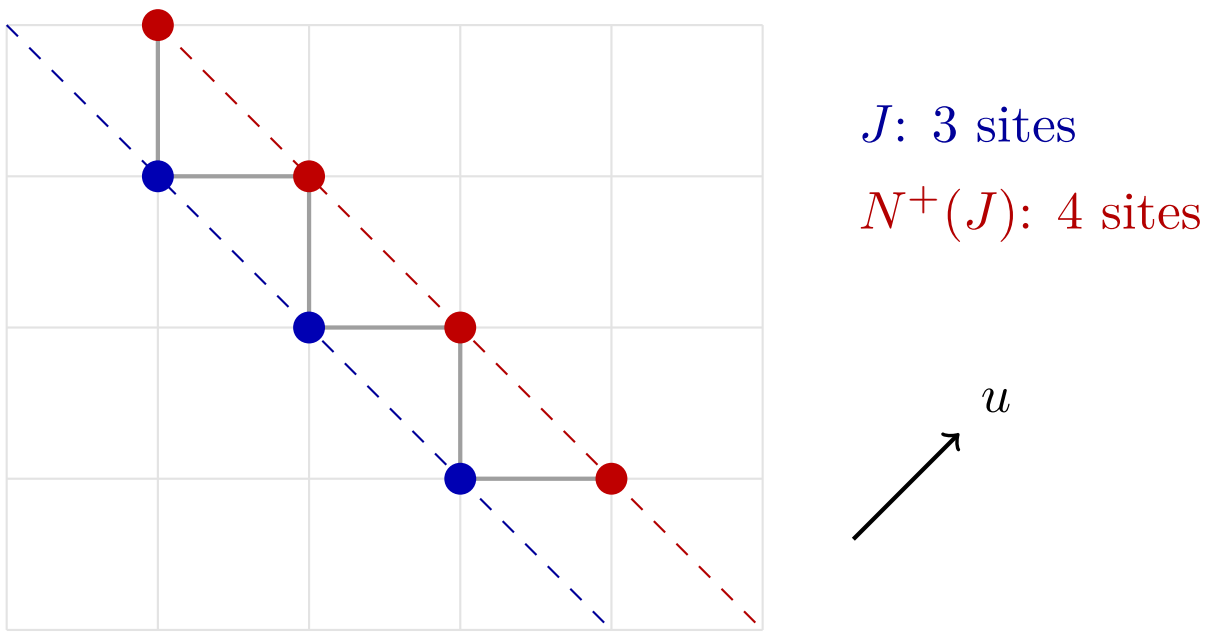

Suppose now that $Q$ solves \eqref{eq:balance} and has a nonconstant term. Let $d$ be the maximum of $d(S)$ over all its nonconstant positioned Pauli strings. The maximum exists even for infinitely many positioned coefficients because the widths are integers between zero and twice the range bound. Since $\cL$ preserves exact support, the widths in $\cE Q$ are also at most $d$. We will derive a contradiction for $d>0$ using a second maximum, the number of sites at one extreme of a support of width $d$.

\subsection{No flip set spans both extreme layers}
\begin{lemma}[Double-end flip exclusion]\label{lem:double}
If $D$ is nonempty and $d(D)=d$, then its coefficient $F_D$ in $Q$ vanishes. The same statement holds in $\cL Q$.
\end{lemma}
\begin{proof}
Write $a=\min_Du$, $b=\max_Du$, so $b-a=d$. Because every monomial $X_D Z_E$ in $Q$ has width at most $d$, the variables of $F_D$ must lie between layers $a$ and $b$. By Lemma~\ref{lem:geometry} there is a site $j$ in layer $b+1$ having a unique neighbor $i$ in the top layer of $D$. Its contribution to the cut is $K_{ij}Z_iZ_j$, so $C_D=C_D^{(0)}+K_{ij}Z_iZ_j$, where $C_D^{(0)}$ does not depend on $Z_j$. The output $X_D e^{-2C_D}F_D$ must be independent of $Z_j$, since any monomial depending on it would have width at least $d+1$. Subtract its evaluations at $Z_j=+1,-1$. The result is
\begin{equation}
 -2e^{-2C_D^{(0)}}F_D\sinh(2K_{ij}Z_i)=0.
\end{equation}
Both the exponential and the hyperbolic sine are nonzero at every internal spin configuration. Thus $F_D=0$. Since $\cE$ preserves $D$, this sector also vanishes in $\cE Q=\lambda\cL Q$. The argument includes $d=0$.
\end{proof}

\subsection{Two-channel normal form on a maximal support}
We use a simple linear-algebra identity. If $p,p'$ in a vector space $U$ and $q,q'$ in a vector space $V$ are two independent pairs, then
\begin{align}
 &(p\otimes V+U\otimes q)\cap(p'\otimes V+U\otimes q')\nonumber\\
 &\hspace{1cm}=\operatorname{span}\{p\otimes q',\ p'\otimes q\}.\label{eq:intersection}
\end{align}
This follows by extending the two pairs to bases and comparing entries of a tensor. It remains valid after tensoring with a common finite-dimensional middle factor.

\begin{lemma}[Two-channel normal form]\label{lem:channels}
Suppose $d>0$. Fix an exact support $S$ of width $d$, with middle sites $S_0=S\setminus(S_-\cup S_+)$. The corresponding coefficient tensor $Q_S$ has a unique form
\begin{equation}\label{eq:channels}
 Q_S=Z_{S_-}\otimes U_S\otimes\cL^{-1}Z_{S_+}
 +\cL^{-1}Z_{S_-}\otimes V_S\otimes Z_{S_+},
\end{equation}
where $U_S,V_S$ belong to the tensor product of traceless single-site spaces over $S_0$ (and are scalars if $S_0$ is empty). Call these the forward and backward channels respectively.
\end{lemma}
\begin{proof}
Let $\mathcal U_\pm$ be the tensor products of the traceless single-site spaces on $S_\pm$. Each end therefore contains only $X,Z,XZ$ at its sites. By Lemma~\ref{lem:double}, every monomial in $Q_S$ has no flip on at least one end, since flips on both ends would span width $d$. Thus $Q_S$ lies in $Z_{S_-}\otimes\mathcal U_++\mathcal U_-\otimes Z_{S_+}$ tensored with the middle space. The identical restriction holds for $(\cL Q)_S$, and the on-site map preserves the exact support. Pulling the latter restriction back gives the same sum with $Z_{S_\pm}$ replaced by $\cL^{-1}Z_{S_\pm}$. On each nonempty end these two vectors are independent, because $s\ne0$ in \eqref{eq:onsite}. Apply \eqref{eq:intersection}. The two resulting tensor directions are independent, so the decomposition is unique. The argument applies separately to each positioned support $S$ because $\cL$ preserves exact support.
\end{proof}

For later use, observe that a maximal-width term of $Q$ having at least one flip on its right end can only arise from its forward channel. Conversely, a maximal-width term of $\cL Q$ having a flip on its left end and no flips on its right end can only arise from the image of the forward channel. These implications follow from the pure $Z$ factor on the appropriate end in \eqref{eq:channels}.

\subsection{The flip width must be exactly one layer shorter}
\begin{lemma}[Unit boundary displacement]\label{lem:width}
Let a nonzero term of $Q$ have width $d>0$ and contain a flip on its right end. Let its positioned flip set be $D$, with $a=\min_Du$ and $b=\max_Du$. Then
\begin{equation}\label{eq:flipwidth}
 b-a=d-1.
\end{equation}
Its complete support spans layers $a-1$ to $b$. The reflected statement holds for a flip on the left end.
\end{lemma}
\begin{proof}
The rightmost layer of the term is $b$, so its leftmost layer is $b-d$. By Lemma~\ref{lem:double}, $b-a\leq d-1$. Suppose instead that $b-a\leq d-2$. Then $b-d\leq a-2$. The cut factor $e^{-2C_D}$ does not depend on any spin at layer $b-d$, because every cut neighbor is at distance at most one in $u$ from $D$. Project $F_D$ onto its Fourier components with nonempty support on layer $b-d$ and denote the result by $F_D^\mathrm{left}$. The chosen nonzero term makes this projection nonzero. It is independent of all variables at $b+1$, since any monomial having both outer layers would exceed width $d$. The projection commutes with multiplication by $e^{-2C_D}$. By the width bound for $\cE Q$, its resulting left-layer component must still be independent of the variables at $b+1$. Choose a unique-predecessor site at $b+1$ using Lemma~\ref{lem:geometry} and subtract its two sign evaluations, exactly as in Lemma~\ref{lem:double}. This forces $F_D^\mathrm{left}=0$, a contradiction. Thus \eqref{eq:flipwidth} follows. Reflection gives the other case.
\end{proof}

\subsection{Exact exchange of the two exterior functions}
Fix a positioned flip set $D$ of width $d-1$ with $D\ne\varnothing$, let $a,b$ be as above, and denote the two exterior layers by $L_-=\{u=a-1\}$ and $L_+=\{u=b+1\}$. The width bound $d$ constrains every term in $X_DF_D$ to the slab $a-1\leq u\leq b+1$, and forbids any simultaneous nonempty Fourier support on $L_-$ and $L_+$. Freeze all internal signs in the layers $a\leq u\leq b$. The remaining functions involve only finitely many exterior sites. Choose the exterior variable sets large enough to include both the variables of $F_D$ and all cut neighbors, and use $\cH_\pm$ for their full function spaces. Then
\begin{equation}\label{eq:sum}
 F_D=f_-(z_-)+f_+(z_+).
\end{equation}
Separate the cut factor exactly as
\begin{align}
 e^{-2C_D}&=E_0(z_0)\ell(z_-)r(z_+),\label{eq:factor}\\
 \ell(z_-)&=\prod_{j\in N^-(D_-)}\exp\big[-2z_j H_j(z_0)\big],\\
 r(z_+)&=\prod_{j\in N^+(D_+)}\exp\big[-2z_j H_j(z_0)\big],\label{eq:r}\qquad
 H_j(z_0)=\sum_{i\in D:\,i\sim j}K_{ij}z_i.
\end{align}
Here $D_\pm$ are the extreme layers of $D$, $z_0$ denotes the internal signs, and $E_0$ is the exponential of the cut terms wholly inside the internal slab. For every fixed $z_0$, $E_0,\ell,r$ are nonvanishing functions. Moreover $\ell$ and $r$ are nonconstant for every such configuration because on each side a unique-predecessor site has $H_j=\pm K_{ij}\ne0$. This is true even if some shared exterior neighbors have vanishing fields.

\begin{lemma}[Exterior-function exchange]\label{lem:exchange}
In this flip sector the exact maximal-width constraints imply
\begin{align}
 F_D&=\alpha_D(z_0)\ell^{-1}+\beta_D(z_0)r^{-1},\label{eq:pre}\\
 e^{-2C_D}F_D&=E_0(z_0)\big(\alpha_D(z_0)r+\beta_D(z_0)\ell\big).\label{eq:post}
\end{align}
The internal functions $\alpha_D,\beta_D$ are uniquely determined.
\end{lemma}
\begin{proof}
By \eqref{eq:sum}, $F_D$ is in $\cH_-\otimes1+1\otimes\cH_+$. The same no-mixed-exterior-support restriction holds after multiplication by the cut factor, by \eqref{eq:balance} and the support bound for $\cL Q$. Thus $\ell rF_D$ lies in that sum, or equivalently
\begin{equation}
 F_D\in(\cH_-\otimes1+1\otimes\cH_+)\cap(\cH_-\otimes r^{-1}+\ell^{-1}\otimes\cH_+).
\end{equation}
At each fixed internal configuration, apply \eqref{eq:intersection} with the independent pairs $(1,\ell^{-1})$ and $(1,r^{-1})$. This gives \eqref{eq:pre}, uniquely, at every internal configuration. Hence $\alpha_D,\beta_D$ are finite functions of the internal signs only. Multiplication gives \eqref{eq:post}. The argument allows arbitrary finite exterior variable sets and does not assume the absence of cancellations between different terms in the same positioned flip sector.
\end{proof}

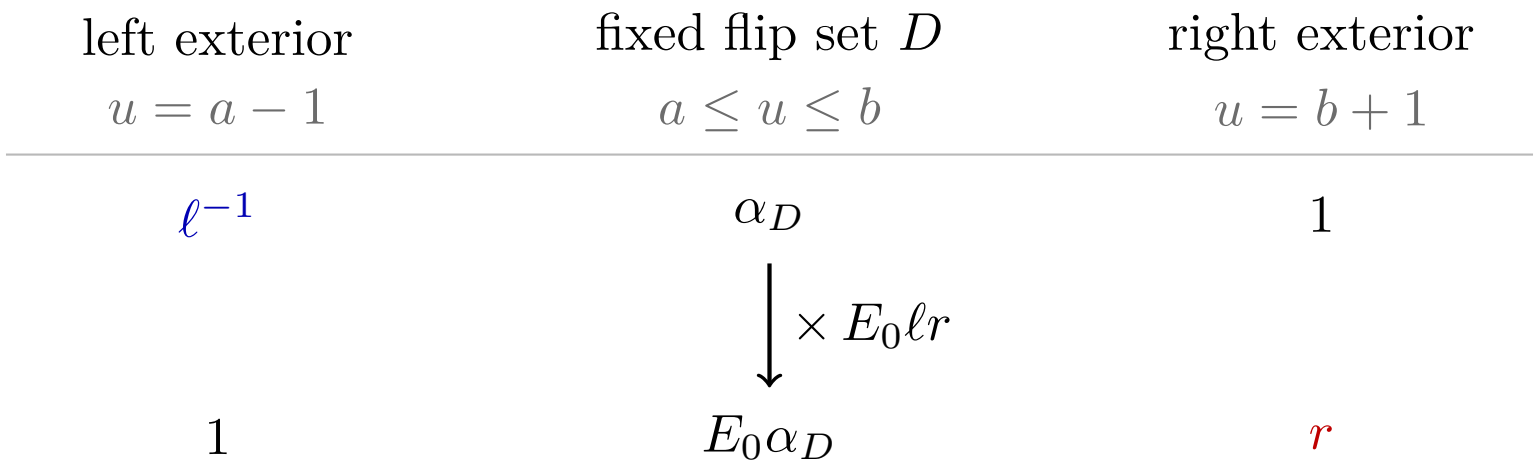
\begin{figure}[htbp]
\centering
\begin{tikzpicture}[x=1cm,y=1cm,every node/.style={font=\small}]
 \node at (0,2.52) {left exterior};
 \node at (3.65,2.52) {fixed flip set $D$};
 \node at (7.3,2.52) {right exterior};
 \node[gray!85!black] at (0,2.04) {$u=a-1$};
 \node[gray!85!black] at (3.65,2.04) {$a\le u\le b$};
 \node[gray!85!black] at (7.3,2.04) {$u=b+1$};
 \draw[gray!55] (-1.4,1.74)--(8.7,1.74);
 \node[blue!70!black] at (0,1.34) {$\ell^{-1}$};
 \node at (3.65,1.34) {$\alpha_D$};
 \node at (7.3,1.34) {$1$};
 \draw[->,thick] (3.65,1.02)--(3.65,.20) node[midway,right] {$\times\, E_0\ell r$};
 \node at (0,-.13) {$1$};
 \node at (3.65,-.13) {$E_0\alpha_D$};
 \node[red!75!black] at (7.3,-.13) {$r$};
\end{tikzpicture}
\caption{Forward channel of the exact boundary exchange \eqref{eq:pre}--\eqref{eq:post}. The left exterior factor cancels and the right exterior factor remains. The backward channel exchanges the two sides.}\label{fig:exchange}
\end{figure}

\subsection{Maximal boundary cardinality and a nonzero Fourier coefficient}
We now prove the theorem for $d>0$. By Lemma~\ref{lem:channels}, a nonzero maximal-width support has at least one nonzero channel. Central reflection of the lattice changes forward to backward channels and preserves both couplings in \eqref{eq:B}. If necessary we replace the entire solution by its reflected solution (no reflection symmetry of $Q$ is assumed). We may therefore assume a forward channel exists. Let
\begin{equation}\label{eq:m}
 m=\max\{|S_+|:d(S)=d,\ U_S\ne0\}.
\end{equation}
The maximum exists because bounded coordinate spans bound the number of sites in each support. Choose an actual positioned support $S$ attaining it. In its forward channel expand $\cL^{-1}Z_{S_+}$ by \eqref{eq:onsite}. Select any nonzero middle Pauli coefficient of $U_S$ and the $sX_iZ_i$ term at every site on $S_+$. The resulting coefficient is nonzero. It cannot be canceled by the backward channel, whose right end is pure $Z$. Let $D$ be the flip set of the resulting term. It has $D_+=S_+$, $|D_+|=m$, and by Lemma~\ref{lem:width}, $b-a=d-1$. Its left end is at $a-1$.

For a nonempty finite $J\subset L_-$ write $[Z_J]_{L_-}$ for partial Fourier extraction in the left exterior variables alone. Concretely, average the function times $Z_J$ over the finitely many left exterior signs in the function and in $J$, holding all other signs fixed. Put $J=S_-$ for the selected support. Every term contributing to $[Z_J]_{L_-}F_D$ has width $d$, left end on $a-1$ and a flip at $b$. Thus only forward channels contribute. The right end of each such term contains $D_+$ and cannot contain any other site, by the definition of $m$. Each factor at a flipped right-end site in \eqref{eq:channels} is $X_i Z_i$ up to its coefficient. We obtain
\begin{equation}\label{eq:aligned}
 [Z_J]_{L_-} F_D=Z_{D_+}\,G_J(z_{<b}),\qquad G_J\not\equiv 0,
\end{equation}
where $z_{<b}$ comprises the relevant internal signs in layers $a,\ldots,b-1$. To see the last assertion, let $u_*\ne0$ be the chosen middle Pauli coefficient of $U_S$. The selected positioned string has coefficient $s^m u_*$. After the factors $X_D,Z_J,Z_{D_+}$ have been removed, its remaining $Z$-label determines that original string uniquely. Hence it is a nonzero Walsh coefficient of $G_J$. This argument takes place after collecting all contributions on each exact support. If $d=1$ then $a=b$, the two extreme sets of $D$ coincide, and $G_J$ is a nonzero constant.

Choose the signs below $b$ so that $G_J\ne0$, then set all $z_i=+1$ on $D_+$, choosing any other signs at $b$ arbitrarily. Equation~\eqref{eq:aligned} stays nonzero. Since $J\ne\varnothing$, the term $\beta_D r^{-1}$ in \eqref{eq:pre} has zero partial coefficient on $J$. Thus $\alpha_D\ne0$ at this configuration. No assumption has been made that the fields of shared neighbors are nonzero at other configurations.

Let $N=N^+(D_+)$. Use the analogous partial Fourier extraction on $L_+$. By \eqref{eq:r}, the coefficient of the product of \emph{all} forward exterior signs is
\begin{equation}\label{eq:top}
 [Z_N]_{L_+}r=(-1)^{|N|}\prod_{j\in N}\sinh(2H_j).
\end{equation}
At the aligned internal configuration, every $H_j$ in this product equals $K_x$, $K_y$, or $K_x+K_y$, and is strictly positive. Equation \eqref{eq:post} therefore gives
\begin{equation}\label{eq:nonzero}
 [Z_N]_{L_+}(e^{-2C_D}F_D)=E_0\alpha_D(-1)^{|N|}\prod_{j\in N}\sinh(2H_j)\not\equiv0,
\end{equation}
where nonvanishing means as a function of internal signs. The other channel $E_0\beta_D\ell$ is independent of all right exterior signs and cannot contribute to this coefficient. Equation~\eqref{eq:nonzero} therefore includes all cancellations within this flip sector.

It follows that $\cE Q$ contains a nonzero Pauli string of flip set $D$, whose leftmost layer is $a$ and whose rightmost layer is $b+1$, with right-end support exactly $N$. Indeed the right-exterior part in \eqref{eq:post} contains no variables outside $N$ and no left-exterior signs. At least one internal Fourier coefficient of \eqref{eq:nonzero} is nonzero, and $D$ ensures a flip at $a$. This output has width $(b+1)-a=d$. By \eqref{eq:balance}, the same support has a nonzero coefficient in $\cL Q$. Since the output has a flip on the left end, it must come from the image of a forward channel in \eqref{eq:channels}. The on-site map does not change the exact support. Hence the new forward channel has $|N|$ right-end sites. But Lemma~\ref{lem:geometry} gives
\begin{equation}\label{eq:contradiction}
 |N|\geq|D_+|+1=m+1,
\end{equation}
contradicting \eqref{eq:m}. Reflection excludes a nonzero backward channel as well. This contradicts the existence of any support of maximal positive width.

\subsection{Zero width and completion}
If the maximum width is zero, every nonempty flip set present in $Q$ has width zero. Lemma~\ref{lem:double} applies with $d=0$ and excludes all those flip sectors. Therefore $Q$ is diagonal. The left side of \eqref{eq:balance} is now $Q$. On each nonempty exact support a diagonal tensor is a scalar multiple of $Z_S$. By \eqref{eq:onsite}, its image under $\cL$ contains a nonzero all-flipped term, of coefficient $(-s)^{|S|}$ times that scalar. No other positioned exact support can contribute to that term. Thus every nonconstant diagonal coefficient must vanish. This yields $Q=c\id$. Since $\cE$ and $\cL$ fix the identity, $\lambda=1$ when $Q\ne0$. Inverting the local similarity \eqref{eq:hatT} completes the proof of Theorem~\ref{thm:main}. \hfill$\square$

\section{Consequences and a lower-dimensional control}\label{sec:implications}
\subsection{No finite-dimensional nontrivial local invariant subspace}
\begin{corollary}\label{cor:invariant}
Any finite-dimensional subspace $W\subset\cW_{\loc}$ invariant under $\Ad_T$ is contained in $\C\id$.
\end{corollary}
\begin{proof}
The induced adjoint map is invertible on the full local space. Its restriction to an invariant finite-dimensional space is injective, hence invertible. Every eigenvector of that restriction lies in the identity line, by Theorem~\ref{thm:main}. The formal identity coefficient is preserved by conjugation because every nonidentity Pauli string is traceless and has a finite local image. A nontrivial Jordan chain with $(\Ad_T-I)Q=c\id$, $c\ne0$, is therefore impossible. The Jordan normal form gives the assertion.
\end{proof}
\begin{corollary}\label{cor:log}
The Hermitian matrix logarithm $\log T_L$ has no uniformly bounded-range additive Pauli representation for arbitrarily large layers, even if its coefficients vary with position and with $L$. More precisely, for $L>2(r+4)$ it has no representation of range at most $r$.
\end{corollary}
\begin{proof}
The matrix in \eqref{eq:T} is positive definite as a congruence of $e^{hA}$. It is nonscalar since its off-diagonal spin-basis matrix elements are nonzero for $h>0$. Its logarithm is therefore nonscalar and commutes with $T_L$. Any fixed-range additive representation for arbitrarily large layers would contradict Corollary~\ref{cor:torus}. This does not rule out a logarithm with spatially decaying interactions.
\end{proof}

\subsection{Finiteness modulo scalars for commuting local circuits}\label{sec:circuit}
Fix integers $d\ge1$ and $r_0\ge0$. A circuit on $\cH_L$ of depth at most $d$ and gate range at most $r_0$ is a product
\begin{equation}\label{eq:circuit}
 U(g)=G_d\cdots G_1,\qquad G_\ell=\prod_a g_{\ell,a}.
\end{equation}
Empty layers are allowed. The gates in each layer are invertible complex matrices acting on pairwise disjoint nonempty sets of sites. Each set admits a lift with both coordinate spans at most $r_0$. A choice of all these sets, ordered by layer, will be called a layout. Gates need not be unitary, positive, translation invariant or identical at different sites. We allow all layouts and all gate entries. In particular, the layout may depend on the parameter when considering a family.

For nonzero matrices write $\pi(U)$ for the line through $U$ in the complex vector space $\Mat(\cH_L)$. Equivalently, $\pi(U)=\pi(V)$ if $U=aV$ for $a\in\C^\times$. Define
\begin{equation}\label{eq:circuitcomm}
 \gateclass_{L,d,r_0}=\{U(g)\text{ of the form \eqref{eq:circuit}}:\ [U(g),T_L]=0\},
 \qquad R=(2d-1)r_0 .
\end{equation}

\begin{theorem}[Projective finiteness and continuous-family rigidity]\label{thm:circuit}
Fix $d\ge1$, $r_0\ge0$ and $L>2(R+4)$ with $R=(2d-1)r_0$. Then $\pi(\gateclass_{L,d,r_0})$ is finite. For these same bounds, let $I$ be a connected topological space and let $\mathcal T_L:I\to\gateclass_{L,d,r_0}$ be continuous. For any $v_0\in I$ there is a unique continuous $a_L:I\to\C^\times$ such that
\begin{equation}\label{eq:circuitrigid}
 \mathcal T_L(v)=a_L(v)\mathcal T_L(v_0),\qquad a_L(v_0)=1.
\end{equation}
In particular, if $\mathcal T_L(v_0)=T_L$, the entire family is proportional to $T_L$. Membership in the circuit class is pointwise. Neither a continuous choice of gates nor a common layout is required.
\end{theorem}

\begin{proof}
\emph{Step 1. Smooth paths in one layout.}
Fix the supports and let the gates $g_{\ell,a}(t)$ vary along a $C^1$ path on $[0,1]$ such that $[U(t),T_L]=0$ throughout, where $U(t)=U(g(t))$. The path need not pass through $T_L$, and only commutation with this fixed matrix is used. Put
\begin{equation}\label{eq:logderivative}
 Q(t)=U(t)^{-1}\dot U(t),\qquad H_\ell=G_\ell\cdots G_1,\qquad H_0=\id .
\end{equation}
Both $U^{-1}$ and $\dot U$ commute with $T_L$, so $[Q,T_L]=0$. Differentiating one layer at a time cancels the later layers in $U^{-1}\dot U$. Gates on disjoint supports commute with each other and with each other's derivatives. Consequently
\begin{equation}\label{eq:productderivative}
 Q=\sum_{\ell=1}^d H_{\ell-1}^{-1}
       \left(\sum_a g_{\ell,a}^{-1}\dot g_{\ell,a}\right)H_{\ell-1}.
\end{equation}

Each $g_{\ell,a}^{-1}\dot g_{\ell,a}$ starts in its gate box. Only gates meeting the current support can enlarge it in one disjoint layer. Lift each such gate by aligning one site of intersection. All its sites lie in the $r_0$-neighborhood of the current box in the maximum norm. After $j\le\ell-1$ layers the box has spans at most $(2j+1)r_0\le R<L/2$, so all lifts agree on overlaps. Thus each summand from layer $\ell$ is supported in a box of spans at most $r_0+2(\ell-1)r_0\le R$. Expanding in positioned Pauli strings and applying Corollary~\ref{cor:torus} gives $Q=b(t)\id$. It follows that
\begin{equation}\label{eq:scalarnorm}
 U(t)=\exp\!\left(\int_0^t b(s)\,ds\right) U(0),\qquad
 b(t)=2^{-L^2}\tr Q(t).
\end{equation}
In particular $\pi(U(t))$ is constant along any such path.

\emph{Step 2. Finitely many classes at fixed layout.}
Identify all complex gate entries with their real and imaginary parts in a finite-dimensional real coordinate space $\mathbb R^N$. For this layout the allowed tuples form
\[
 X=\left\{g\in\mathbb R^N:
 \begin{array}{l}
 |\det g_{\ell,a}|^2>0\ \text{for all gates},\\
 \operatorname{Re}[U(g),T_L]=\operatorname{Im}[U(g),T_L]=0
 \end{array}\right\}.
\]
The last equations are entrywise. Extension of each gate by identities is linear in its entries, and the circuit product is polynomial. Thus $X$ is semialgebraic. Semialgebraic sets allow arbitrary real coefficients, so the entries of $T_L$ need not be algebraic.

By the finite Nash cell decomposition theorem \cite[Definition~1.2 and Theorem~1.3]{coste}, $X$ is a finite disjoint union of cells, each a point or Nash diffeomorphic to an open box $(-1,1)^k$. In the latter case any two tuples are joined by the image of the straight segment between their box coordinates. The resulting path of gate tuples is $C^1$ and stays in $X$. Step~1 shows that the image of each cell lies in a single projective class. This also holds for point cells and proves finiteness for this layout.

\emph{Step 3. All layouts and continuous families.}
The finite site set has only finitely many subsets and hence only finitely many collections of pairwise disjoint nonempty supports per layer. For fixed $d$ there are therefore only finitely many layouts. The union of their finite projective images is finite. A finite subset of complex projective space is discrete in its relative topology. Since $v\mapsto\pi(\mathcal T_L(v))$ is continuous and $I$ is connected, the image is a single point. Writing $U_0=\mathcal T_L(v_0)$, the scalar in \eqref{eq:circuitrigid} is necessarily
\[
 a_L(v)=2^{-L^2}\tr\!\left(U_0^{-1}\mathcal T_L(v)\right).
\]
This proves continuity, and invertibility implies nonvanishing. The same formula gives $C^1$ regularity for $C^1$ matrix families on intervals, and continuity with piecewise $C^1$ regularity for continuous, piecewise $C^1$ families.
\end{proof}

\begin{remark}[Scope and nonemptiness]
Finiteness holds at fixed $(L,d,r_0)$ and $T_L$, with no uniform count in $L$. The identity and global spin reversal give distinct on-site classes. For large $L$, $T_L$ has depth at most $13$ at range one. In each direction the cycles split into at most three matchings, giving at most six layers per bond half and one on-site layer between them. Gate norms and inverse norms are unrestricted. If $r_0=L-1$, a single gate can instead realize every real power of $T_L$ on the whole torus.
\end{remark}

\begin{corollary}[Real powers and a depth bound]\label{cor:powers}
Define $T_L^v=\exp(v\log T_L)$ using the Hermitian logarithm. For $L>2((2d-1)r_0+4)$ there are only finitely many $v\in\mathbb R$ for which a nonzero scalar multiple of $T_L^v$ can be realized by \eqref{eq:circuit}. Thus if such realizations exist at infinitely many distinct real exponents on one layer with common depth and range bounds, then
\begin{equation}\label{eq:depthbound}
 (2d-1)r_0\ge L/2-4.
\end{equation}
In particular, realization on an interval with nonempty interior requires depth growing at least linearly in $L$ at fixed positive gate range.
\end{corollary}
\begin{proof}
Every such realization commutes with $T_L$. The positive definite nonscalar matrix $T_L$ has two eigenvalues $\mu_1>\mu_2>0$. If $T_L^v$ and $T_L^{v'}$ were proportional, comparing their actions on the two eigenspaces would give $(\mu_1/\mu_2)^{v-v'}=1$, hence $v=v'$. The projective classes of the powers are therefore distinct. Theorem~\ref{thm:circuit} gives finiteness under its size condition, and the contrapositive gives \eqref{eq:depthbound}. No common choice of gates, or regularity in the exponent, enters this argument.
\end{proof}
\subsection{Isolation for local scalar weights on two layers}\label{sec:weights}
In this subsection $L\ge2$ and $0<K_x,K_y,K_z<\infty$. Fix an integer $r_0\ge0$. Write $\Sigma_L=\{\pm1\}^{\Lambda_L}$, $\Omega_L=\Sigma_L\times\Sigma_L$ and $\omega=(\sigma,\tau)$. A function on $\Omega_L$ is local of range at most $r_0$ if the union of the sites it uses on both layers lifts into a single transverse box of coordinate spans at most $r_0$. Let $\mathcal A_{L,r_0}$ be the complex span of such functions, including constants. The bound is on each summand of the logarithmic weight ratio. For example, with $(\theta_j\sigma)_i=\sigma_{i+j}$, one may take
\begin{equation}\label{eq:deform}
 U_{\sigma,\tau}=(T_L)_{\sigma,\tau}\exp w(\sigma,\tau),\qquad
 w(\sigma,\tau)=\sum_{j\in\Lambda_L}v_j(\theta_j\sigma,\theta_j\tau),
\end{equation}
where each $v_j$ samples both layers in one local box. The sum may involve every site. Range zero allows on-site pairs, and range one allows arbitrary interactions on elementary cubes. With $\odot$ and $\Exp$ acting entrywise, define
\[
 \mathcal B_{L,r_0}=\{T_L\odot\Exp(w):w\in\mathcal A_{L,r_0}\},\qquad
 \mathcal Z_{L,r_0}=\{\pi(U): U\in\mathcal B_{L,r_0},\ [U,T_L]=0\}.
\]
All entries are nonzero. We allow singular $U$ and require no circuit representation. The projective topology is the usual complex topology.

\begin{corollary}[Local isolation and continuous scalar-weight rigidity]\label{cor:spectral}
Fix $L>2(r_0+6)$ and the reference matrix $T_L$ of \eqref{eq:T}. The point $\pi(T_L)$ is isolated in $\mathcal Z_{L,r_0}$. Equivalently, some projective neighborhood $\mathcal N$ of $\pi(T_L)$ satisfies
\[
 \mathcal N\cap\mathcal Z_{L,r_0}=\{\pi(T_L)\}.
\]
Let $I$ be a connected topological space and $U:I\to\mathcal B_{L,r_0}$ a continuous matrix family with $[U(v),T_L]=0$ for every $v\in I$. If $\pi(U(v_0))=\pi(T_L)$ for some $v_0\in I$, then $U(v)=a_L(v)T_L$ throughout $I$ for a unique continuous $a_L:I\to\C^\times$. In particular $a_L(v_0)=1$ when $U(v_0)=T_L$. The logarithms and their local decompositions may be chosen independently at each parameter.
\end{corollary}

\begin{proof}
Write $T=T_L$, $\mathcal A=\mathcal A_{L,r_0}$ and fix a reference pair $\omega_*\in\Omega_L$. Remove the scalar freedom by using the subspace
\[
 V=\{w\in\mathcal A:w(\omega_*)=0\},\qquad
 \mathcal A=\C\,1\oplus V .
\]
Working with functions on $\Omega_L$ also removes any redundancy in their decomposition into local terms.

\emph{Step 1. Injectivity of the normalized linearization.}
Consider the holomorphic map $F:V\to\Mat(\cH_L)$ defined by
\[
 F(w)=[T,T\odot\Exp(w)].
\]
It has $F(0)=0$ and $DF(0)f=[T,X(f)]$ with $X(f)=T\odot f$. Write $\chi_{S,R}(\sigma,\tau)=\prod_{i\in S}\sigma_i\prod_{i\in R}\tau_i$ for the Walsh characters. Call a pair $(S,R)$ allowed if $S\cup R$ fits in one transverse box of spans at most $r_0$, including the empty pair. Expanding each local function in characters shows that $\mathcal A$ is spanned by precisely the allowed characters. Conversely, each such character is itself local. For $f\in V$ the expansion gives
\begin{equation}\label{eq:insertion}
 X(f)=\sum_{(S,R)\ \mathrm{allowed}} \widehat f(S,R)\, Z_S T Z_R .
\end{equation}
If $DF(0)f=0$, then $[T,T^{-1}X(f)]=T^{-1}[T,X(f)]=0$. Moreover,
\begin{equation}\label{eq:weightderivative}
 T^{-1}X(f)=\sum_{(S,R)\ \mathrm{allowed}}\widehat f(S,R)
 \left(e^{-B/2}e^{-hA}Z_S e^{hA}e^{B/2}\right) Z_R .
\end{equation}
Indeed the inner half bond layer cancels because $Z_S$ commutes with $B$. On-site conjugation leaves the support $S$ unchanged, and conjugation by the remaining bond layer reaches at most its nearest neighbors. The product with $Z_R$ lies in the original joint box enlarged by one on each side. Its spans are at most $r_0+2$, including when $S$ or $R$ is empty. Corollary~\ref{cor:torus} applies because $L>2((r_0+2)+4)$. It gives $T^{-1}X(f)=c\id$, so $T\odot f=cT$. All entries of $T$ are nonzero, hence $f$ is constant. The normalization forces $f=0$.

\emph{Step 2. Local isolation in logarithmic coordinates.}
Since $DF(0)$ is injective between finite-dimensional complex spaces, it has a linear left inverse $J:\Mat(\cH_L)\to V$. Take the inverse on its image and extend by zero on a complementary subspace. The derivative of $J\circ F$ at zero is $I_V$. By the inverse function theorem, $J\circ F$ is one-to-one on a neighborhood $W\subset V$ of zero. Thus
\[
 w\in W,\quad F(w)=0\quad\Longrightarrow\quad w=0.
\]
This also holds trivially if $V=\{0\}$.

\emph{Step 3. Local isolation in matrix coordinates.}
A representative logarithm of a nearby weight need not be small. To avoid assuming any continuity of representatives, use the projectively invariant ratios
\[
 q_\omega(U)=\frac{U_\omega\,T_{\omega_*}}{T_\omega\,U_{\omega_*}}
 \quad(\omega\in\Omega_L).
\]
They are continuous in the projective chart $U_{\omega_*}\ne0$, equal to one at $\pi(T)$ and satisfy $q_{\omega_*}=1$. For $\pi(U)$ sufficiently close to $\pi(T)$ let $z_\omega=\operatorname{Log}q_\omega(U)$ with the branch near one satisfying $\operatorname{Log}1=0$. Then $z_{\omega_*}=0$ and $\|z\|_\infty\to0$ as $\pi(U)\to\pi(T)$.

For $U\in\mathcal B_{L,r_0}$ choose \emph{any} $w\in\mathcal A$ representing it. There are integers $k_\omega$ such that
\[
 z_\omega=w(\omega)-w(\omega_*)+2\pi\ii k_\omega .
\]
For every character $\chi$ outside the allowed set, the terms $w(\omega)$ and $-w(\omega_*)$ have zero coefficient on $\chi$. Since $\chi(\omega)=\pm1$,
\[
 \sum_{\omega\in\Omega_L}\chi(\omega) z_\omega\ \in\ 2\pi\ii\,\Z .
\]
For fixed $L$ the whole vector $z$ can be made small enough that $|\Omega_L|\|z\|_\infty<2\pi$. Then every such unnormalized sum has modulus strictly less than $2\pi$ and must vanish. Completeness of the Walsh basis gives $z\in\mathcal A$, and $z_{\omega_*}=0$ gives $z\in V$. By continuity we can shrink the neighborhood further so that $z\in W$. Now $T\odot\Exp(z)=(T_{\omega_*}/U_{\omega_*})U$. If $U$ commutes with $T$, then $F(z)=0$ and Step~2 gives $z=0$. This proves isolation of the projective point.

\emph{Step 4. Continuous families.}
The singleton $\{\pi(T)\}$ is open in $\mathcal Z_{L,r_0}$ by isolation and closed there since projective space is Hausdorff. Its inverse image under $v\mapsto\pi(U(v))$ is open and closed in $I$ and contains $v_0$. It is therefore all of $I$. The formula $a_L(v)=U(v)_{\omega_*}/T_{\omega_*}$ proves uniqueness, continuity and nonvanishing.
\end{proof}

\paragraph{Scope of the corollary.}
The isolation assertion concerns $\pi(T_L)$. The family need not stay in $\mathcal N$. If the parameter space is disconnected, the argument applies on the component containing the base point. Commutation is with the same $T_L$ at every parameter. No pairwise commutation of the family is assumed. For an analytic family the entry ratio in Step~4 is analytic. The bound $L>2(r_0+6)$ suffices for isolation. If commutation is known only for $L\ge L_0$, both inequalities must hold to apply the corollary. The neighborhoods may depend on $L$ and the couplings.

Locality is essential. If $r_0=L-1$, every function on $\Omega_L$ is allowed. Then $U(t)=T_L+t\id$ for $t\ge0$ has a real entrywise logarithmic ratio, commutes with $T_L$ and passes through $T_L$. For $t>0$ it is not proportional to $T_L$, since the off-diagonal entries are unchanged and the diagonal entries vary.

\paragraph{Example. Global spin reversal.}
For every $L\ge2$ let $P=\prod_{i\in\Lambda_L} X_i$. Since $P X_iP=X_i$ and $P Z_iP=-Z_i$, both $A$ and $B$ are invariant under conjugation by $P$. Hence $[P,T_L]=[PT_L,T_L]=0$. In the spin basis $P|\sigma\rangle=|-\sigma\rangle$. With $B(\sigma)$ the eigenvalue of $B$ on $|\sigma\rangle$ and $c_L=(2\sinh 2K_z)^{-L^2/2}$, we have
\[
 (T_L)_{\sigma,\tau}
 =c_L\exp\!\left(\frac{B(\sigma)+B(\tau)}2+K_z\sum_i\sigma_i\tau_i\right).
\]
As $B(-\sigma)=B(\sigma)$, reversing just the first layer gives
\begin{equation*}
 \frac{(PT_L)_{\sigma,\tau}}{(T_L)_{\sigma,\tau}}
 =\frac{(T_L)_{-\sigma,\tau}}{(T_L)_{\sigma,\tau}}
 =\exp\!\left(-2K_z\sum_i\sigma_i\tau_i\right).
\end{equation*}
This exponent is a sum of on-site terms. Thus $PT_L\in\mathcal B_{L,0}$, even though $P$ itself is a single Pauli string supported on the whole torus. The ratio takes the distinct values $e^{-2K_zL^2}$ and $e^{2K_zL^2}$ at $\tau=\sigma$ and $\tau=-\sigma$, respectively. In particular $\pi(PT_L)\ne\pi(T_L)$.

In fact $\pi(PT_L)$ is also isolated under the size hypothesis of Corollary~\ref{cor:spectral}. For $U=T_L\odot\Exp(w)$ the logarithmic weight of $PU$ relative to $T_L$ can be taken to be
\[
 w^P(\sigma,\tau)=w(-\sigma,\tau)-2K_z\sum_i\sigma_i\tau_i.
\]
The sign change preserves each local box, and the added terms have range zero. Also $[PU,T_L]=P[U,T_L]$. Since $P^2=\id$, left multiplication by $P$ induces a homeomorphism of $\mathcal Z_{L,r_0}$ onto itself that interchanges the two points. Under $L>2(r_0+6)$ these points are thus distinct singleton connected components. No connected continuous family in the commuting weight class can meet both. Even at range zero, positivity of the entries alone does not imply uniqueness.

\newpage
\paragraph{Varying the vertical coupling.}
We now keep the reference matrix and its normalization fixed and vary only the vertical interaction. Write $N=L^2$, $S=e^{B/2}$ and
\[
 D_\kappa=(e^{\kappa st})_{s,t=\pm1}
 =\begin{pmatrix}e^\kappa&e^{-\kappa}\\e^{-\kappa}&e^\kappa\end{pmatrix},
 \qquad V_\kappa=D_\kappa^{\otimes N},\qquad
 U_\kappa=c_L S V_\kappa S .
\]
For every real $\kappa$ the entrywise ratio to $T_L$ is
\[
 \frac{(U_\kappa)_{\sigma,\tau}}{(T_L)_{\sigma,\tau}}
 =\exp\!\left((\kappa-K_z)\sum_{i\in\Lambda_L}\sigma_i\tau_i\right).
\]
Thus the whole curve lies in $\mathcal B_{L,0}$, with $U_{K_z}=T_L$ and $U_{-K_z}=PT_L$.

\begin{vertical}[Commutation for all real vertical couplings]
For $L\ge2$ and $0<K_x,K_y,K_z<\infty$,
\[
 [U_\kappa,T_L]=0\quad\Longleftrightarrow\quad \kappa\in\{-K_z,K_z\},
 \qquad \kappa\in\mathbb R.
\]
This statement does not require the size bound of Corollary~\ref{cor:spectral}.
\end{vertical}
\begin{proof}
Both listed matrices commute with $T_L$ by spin reversal. For necessity write $V=V_{K_z}$. Cancelling the outer factors $S$ and the common scalar $c_L^2$ gives
\[
 [U_\kappa,T_L]=0
 \quad\Longleftrightarrow\quad
 V_\kappa e^B V=V e^B V_\kappa .
\]
Since $\det D_{K_z}=2\sinh(2K_z)>0$, multiply on the left and right by $V^{-1}$. The matrices $D_\kappa$ and $D_{K_z}$ are linear combinations of $\id$ and the one-site Pauli matrix $X$, so they commute. The equation is therefore equivalent to $[M_\kappa,e^B]=0$, where
\[
 M_\kappa=V^{-1}V_\kappa=(a_\kappa\id+b_\kappa X)^{\otimes N},\qquad
 a_\kappa=\frac{\sinh(K_z+\kappa)}{\sinh(2K_z)},\quad
 b_\kappa=\frac{\sinh(K_z-\kappa)}{\sinh(2K_z)} .
\]
These coefficients follow by multiplying $D_{K_z}^{-1}D_\kappa$. No inverse of $D_\kappa$ is needed. In particular, the reduction holds at $\kappa=0$, where $D_0$ is the all-ones matrix and $U_0$ has rank one.

Let $\sigma$ be all plus and let $\tau$ differ at a single site. In each direction one incoming and one outgoing bond term change sign in \eqref{eq:B}. For $L=2$ these terms have the same neighbor but are counted separately in the sums of \eqref{eq:bondsum}. Hence
\[
 B(\sigma)-B(\tau)=4(K_x+K_y)>0,\qquad
 (M_\kappa)_{\sigma,\tau}=a_\kappa^{N-1}b_\kappa .
\]
The second equality uses $N-1$ diagonal factors and one off-diagonal factor. Since $e^B$ is diagonal, the corresponding commutator entry is
\[
 [M_\kappa,e^B]_{\sigma,\tau}
 =\big(e^{B(\tau)}-e^{B(\sigma)}\big)a_\kappa^{N-1}b_\kappa .
\]
Since $N>1$, its vanishing forces $a_\kappa=0$ or $b_\kappa=0$. On the real axis $\sinh$ vanishes only at zero. This gives $\kappa=-K_z$ or $\kappa=K_z$, respectively, regardless of the signs of the coefficients outside $[-K_z,K_z]$.
\end{proof}

\emph{The one-site exception.} For $L=1$ the bonds in \eqref{eq:bondsum} are self-loops, so $B$ is scalar and all $D_\kappa$ commute with $D_{K_z}$. The restriction $L\ge2$ is necessary. The proposition classifies only this one-parameter family. Corollary~\ref{cor:spectral} concerns the larger class of position-dependent local weights near the physical projective point.

\newpage
\subsection{Why the proof is genuinely higher dimensional}\label{sec:chain}
When $K_y=0$, the transverse layer decouples into chains. The effective forward neighborhood of a set in a diagonal layer then uses only one direction and has the same cardinality as the set. The contradiction \eqref{eq:contradiction} no longer applies. This is consistent with the known two-dimensional Ising solution, and one can exhibit a real-coupling conserved direction explicitly.

On a periodic chain of at least three sites take $B=K\sum_i Z_iZ_{i+1}$ and $T=e^{B/2}e^{hA}e^{B/2}$. Let $v=\tanh(2K)$ and consider the insertion with symmetric coefficients
\begin{equation}
 X=\sum_i \left[ Z_i T Z_i-\frac{v}{2} Z_iT(Z_{i-1}+Z_{i+1})\right].\label{eq:chainX}
\end{equation}
Then $T^{-1}X$ is a nonscalar finite-range additive conserved operator. For a direct check, use symmetry of the coefficients in \eqref{eq:chainX} to interchange the two insertions when evaluating $XT^{-1}$. Write $x_1=Z_iZ_{i-1}$, $x_2=Z_iZ_{i+1}$ and $p=x_1+x_2$ at site $i$. By \eqref{eq:hyperbolic} the contributions at that site to $T^{-1}X$ and $XT^{-1}$, respectively, are
\[
 c(1-vp/2)-s X_i e^{Kp}(1-vp/2),\qquad
 c(1-vp/2)-s X_i e^{-Kp}(1+vp/2).
\]
For the second expression, moving the left insertion past $X_i$ reverses the sign of the central $Z_i$ but leaves $Z_{i\pm1}$ unchanged. Thus $T^{-1}X=XT^{-1}$ follows from
\begin{equation}\label{eq:chainidentity}
 e^{2K(x_1+x_2)}\left(1-\tfrac v2(x_1+x_2)\right)
 =1+\tfrac v2(x_1+x_2).
\end{equation}
This holds for each of the four possible sign pairs. The insertion is not proportional to $T$ because its spin-basis ratio is a nonconstant two-layer function. Thus the one-dimensional transverse control genuinely has nontrivial finite-range commuting directions for real couplings. This example identifies the role of strict neighborhood growth in the proof.

\section{Independent Clifford-point certificate}\label{sec:clifford}
We now give an independent calculation on the isotropic curve. The complex specialization below permutes Pauli strings up to phases. It yields an eigenoperator statement at that point, a quantitative growth law, and, by a separate rank argument, a generic result for translation-invariant conserved densities on the physical curve.

\subsection{Specialization to a Laurent-polynomial automaton}
Set $K_x=K_y=K_z=K$, $B=KB_0$, and $w=e^{2K}$. The two-step conjugation factors are rational functions of $w$, given by
\begin{align}\label{eq:rational}
 \cosh 2K&=(w+w^{-1})/2,& \sinh 2K&=(w-w^{-1})/2,\\
 \cosh 2h&=(w^2+1)/(w^2-1),& \sinh 2h&=2w/(w^2-1).\nonumber
\end{align}
At $w=\ii$, choose $K=\ii\pi/4$, $h=-\ii\pi/4$. The two-step transfer becomes
\begin{equation}
 \widehat T_C=e^{-\ii\pi A/4}e^{\ii\pi B_0/4}.
\end{equation}
Its adjoint action permutes individual Pauli monomials up to nonzero phases. In the usual CQCA encoding \cite{svw,guetschow}, write $a(x,y),b(x,y)$ for the binary Laurent polynomials recording $X$ and $Z$ labels of a finite pattern, in $\cR=\F_2[x^{\pm1},y^{\pm1}]$. The variables $x,y$ encode lattice translations. The edge rotations act as $(a,b)\mapsto(a,b+fa)$, where $f=x+x^{-1}+y+y^{-1}$. The four incident edges give a vanishing self-contribution modulo two and one term from each neighboring site. The on-site rotation acts as $(a,b)\mapsto(a+b,b)$. Therefore
\begin{equation}\label{eq:M}
 M(x,y)=\begin{pmatrix}1+f&1\\ f&1\end{pmatrix},\quad
 f=x+x^{-1}+y+y^{-1},\quad \det M=1,\quad \tr M=f.
\end{equation}
An additive density can be invariant even if its constituent strings move. Thus the relevant question is whether a nonzero pattern can be periodic \emph{up to translation} \cite{guetschow,zimboras,kapustin}.

\begin{proposition}[Newton-polygon obstruction]\label{prop:cliff}
For $M$ in \eqref{eq:M}, no nonzero $v\in\cR^2$ satisfies $M^nv=x^ay^b v$ with $n\geq1$ and $a,b\in\Z$.
\end{proposition}
\begin{proof}
In the fraction field, such an equation would give an eigenvalue $m=x^ay^b$ of $M^n$, and determinant one would force $\tr M^n=m+m^{-1}$. In characteristic two the Cayley--Hamilton relation gives $D_0=0$, $D_1=f$, $D_{n+1}=fD_n+D_{n-1}$ for $D_n=\tr M^n$. For $n\ge1$, $D_n$ is monic of degree $n$ in $f$. Each of $x^{\pm n},y^{\pm n}$ has coefficient one and cannot come from lower-degree terms. Every monomial lies in the convex hull of those four exponents. Thus the Newton polygon is the two-dimensional diamond
\begin{equation}\label{eq:newton}
 \mathcal N(D_n)=\operatorname{conv}\{(n,0),(-n,0),(0,n),(0,-n)\}.
\end{equation}
In contrast, the support of $m+m^{-1}$ spans at most a line segment (and the polynomial is zero if $m=1$), a contradiction.
\end{proof}

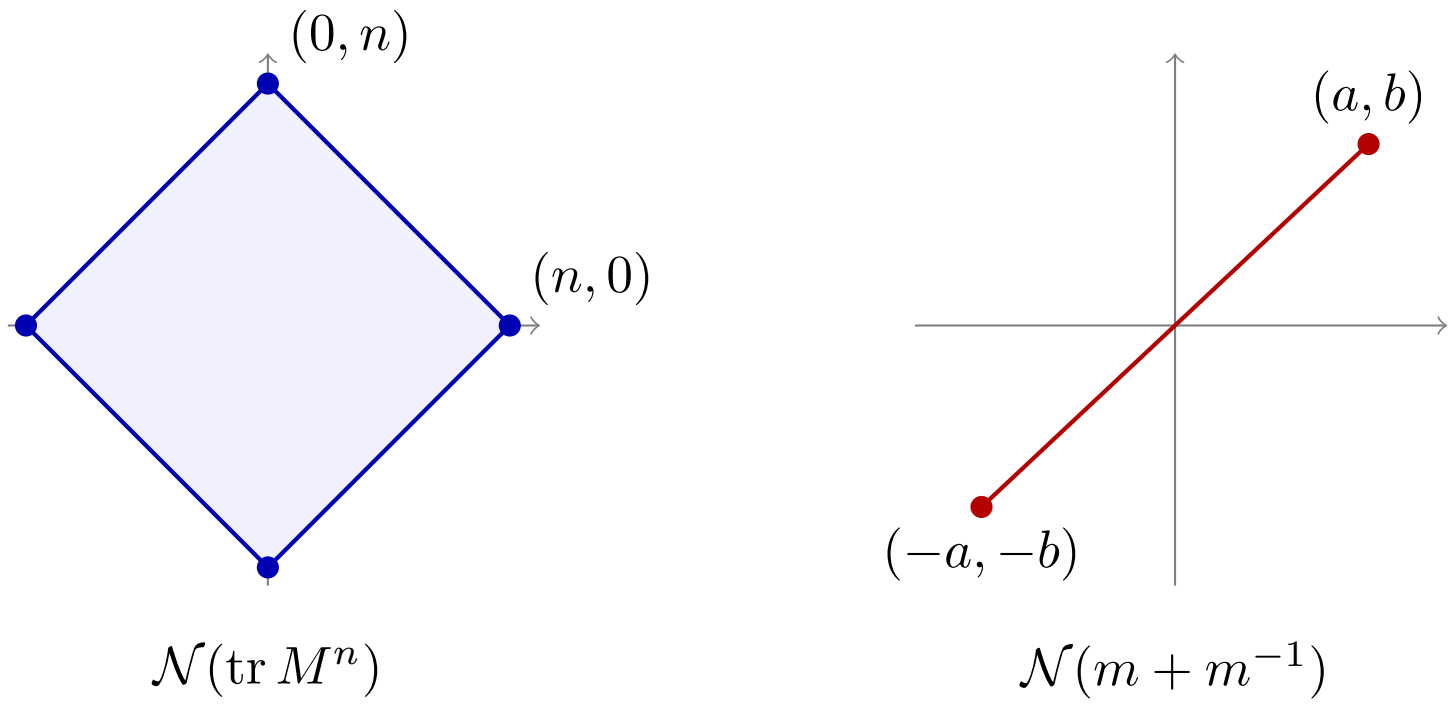
\begin{figure}[htbp]
\centering
\begin{tikzpicture}[scale=.8, every node/.style={font=\small}]
 \begin{scope}
 \draw[->,gray] (-2.15,0)--(2.25,0);\draw[->,gray] (0,-2.15)--(0,2.25);
 \draw[blue!70!black,thick,fill=blue!6] (2,0)--(0,2)--(-2,0)--(0,-2)--cycle;
 \foreach \a/\b in {2/0,0/2,-2/0,0/-2}{\fill[blue!70!black] (\a,\b) circle(2.6pt);}
 \node[above right] at (2,0){$(n,0)$};\node[above right] at (0,2){$(0,n)$};
 \node at (0,-2.85){$\mathcal N(\tr M^n)$};
 \end{scope}
 \begin{scope}[xshift=7.5cm]
 \draw[->,gray] (-2.15,0)--(2.25,0);\draw[->,gray] (0,-2.15)--(0,2.25);
 \draw[red!70!black,thick] (-1.6,-1.5)--(1.6,1.5);
 \fill[red!70!black] (1.6,1.5) circle(2.6pt);\fill[red!70!black] (-1.6,-1.5) circle(2.6pt);
 \node[above] at (1.6,1.5){$(a,b)$};\node[below] at (-1.6,-1.5){$(-a,-b)$};
 \node at (0,-2.85){$\mathcal N(m+m^{-1})$};
 \end{scope}
\end{tikzpicture}
\caption{The trace of an iterate has a two-dimensional Newton polygon, incompatible with any monomial eigenvalue of that iterate.}\label{fig:newton}
\end{figure}

\begin{corollary}\label{cor:C}
At the complex Clifford point the only nonzero eigenoperators in $\cW_{\loc}$ are scalar multiples of $\id$, with eigenvalue one. In $\cV_{\loc}$ these correspond to constant densities.
\end{corollary}
\begin{proof}
First use the two-step representation. Pick a nonidentity positioned string with a nonzero coefficient. Since the conjugation is an invertible phase-weighted permutation and the eigenvalue is nonzero, every forward iterate has a nonzero coefficient. A fixed range permits only finitely many patterns up to translation, even when there are infinitely many nonzero positioned coefficients. Two iterates must therefore have the same pattern up to a translation. Starting with the earlier iterate, this gives $M^nv=x^ay^bv$ for a nonzero pattern $v$ and some $n\ge1$, contrary to Proposition~\ref{prop:cliff}. This orbit argument \cite{zimboras} uses no equality of coefficients on translates. At the complex point the local similarity \eqref{eq:hatT} and its inverse still preserve finite range and commute with translations, so the assertion carries over to the symmetric transfer matrix.
\end{proof}

\subsection{Quantitative support growth}
For $v=(a,b)^{\mathsf T}\ne0$ let $S(v)\subset\Z^2$ be the union of the exponent supports of $a$ and $b$, with empty support for a zero component. Write $W_x(v)$ and $W_y(v)$ for the maximum minus the minimum of the corresponding coordinate on $S(v)$.
\begin{proposition}\label{prop:growth}
For any $0\ne v\in\cR^2$, the coordinate widths of $M^nv$ satisfy
\begin{equation}\label{eq:growth}
 W_x(M^nv)=2n+O(1),\qquad W_y(M^nv)=2n+O(1)
 \quad(n\to\infty),
\end{equation}
where the constants depend on $v$.
\end{proposition}
\begin{proof}
The characteristic polynomial $\lambda^2+f\lambda+1$ has no root in $\F_2(x,y)$. If it did, both the root and its inverse would be integral over the Laurent polynomial ring, which is integrally closed. Thus both would belong to that ring and the root would be a unit, hence a monomial. An eigenvector over the fraction field can be cleared of denominators to give a nonzero Laurent-polynomial vector, contradicting Proposition~\ref{prop:cliff} for $n=1$. In the completion $\F_2(y)((x^{-1}))$ the two roots have expansions $\lambda_+=x(1+O(x^{-1}))$ and $\lambda_-=x^{-1}(1+O(x^{-1}))$. Indeed, set $t=x^{-1}$ and $\lambda=xu$. The equation becomes $u^2+(1+(y+y^{-1})t+t^2)u+t^2=0$. At $(t,u)=(0,1)$ the polynomial vanishes and its $u$-derivative is one. Thus the coefficients of $u(t)$ are determined recursively. The other root of the original equation is $\lambda_-=\lambda_+^{-1}$. The projections of the original nonzero rational vector onto both eigenspaces are nonzero, since otherwise the corresponding eigenvalue would belong to the fraction field (take a ratio using a nonzero component). Thus the two summands in the spectral decomposition of $M^nv$ have highest $x$-degrees $n+c_+$ and $-n+c_-$, with fixed constants. For large $n$ these degrees cannot cancel, and the highest degree is $n+O(1)$. At $x=0$ the same reasoning with $x^{-1}$ gives the lowest degree $-n+O(1)$. The arguments for $y$ are identical. This proves \eqref{eq:growth}, which concerns bounding widths, not the occupied area or weight of a pattern.
\end{proof}

On a one-dimensional transverse chain, $f=x+x^{-1}$ and the characteristic polynomial factors as $(\lambda+x)(\lambda+x^{-1})$. For example $(1,1+x^{-1})^{\mathsf T}$ is a monomial-eigenvalue mode with eigenvalue $x$. With the indicated Clifford phases it corresponds to $Y_iZ_{i-1}\mapsto Y_{i+1}Z_i$. Thus the Newton obstruction is likewise absent in the lower-dimensional control.

\subsection{Rational specialization to physical couplings}\label{sec:rat}
For a fixed nonnegative integer $r$ let $\cV_r^0$ be the span of the nonidentity orbit sums in $\cV_r$, and put $n_r=\dim\cV_r$. Define
\begin{equation}\label{eq:reduced}
 C_r(w)=(\Ad_{\widehat T(w)}-I)|_{\cV_r},\qquad
 \widetilde C_r(w)= C_r(w)|_{\cV_r^0}:\cV_r^0\longrightarrow\cV_{r+2}^0 .
\end{equation}
The identity column of $C_r$ is zero, and the identity row vanishes by tracelessness. The two-step map increases the span by at most two. In the orbit basis of real strings $X_DZ_E$, the entries are in
$\Z[1/2,w,w^{-1},(w^2-1)^{-1}]$ by \eqref{eq:rational} and \eqref{eq:hyperbolic}. Indeed one expands a representative and collects all outputs in each translation class, using translation covariance.

By Corollary~\ref{cor:C}, $\widetilde C_r(\ii)$ has rank $n_r-1$. Some $(n_r-1)\times(n_r-1)$ minor is therefore nonzero at $\ii$. Clearing denominators gives a nonzero integer polynomial. For $w>1$ there are no poles and only finitely many possible zeros of this minor, all algebraic. Taking the union over $r$ excludes nonconstant translation-invariant finite-range conserved densities outside a countable exceptional set. The similarity \eqref{eq:hatT} preserves finite range in both directions, although it may change individual spans.

This specialization tests eigenvalue one on $\cV_{\loc}$. At the Clifford point the orbit argument covers all eigenvalues and positions. For real $w>1$, Section~\ref{sec:proof} excludes a rank drop even at a zero of the chosen minor. Appendix~\ref{app:arithmetic} gives independent certificates at certain algebraic values.

\section{Discussion and outlook}\label{sec:discussion}
The strict expansion of a finite diagonal-layer set enters the proof only after the two boundary functions have been determined exactly. This order matters. At $K_x=K_y$ two opposite predecessor spins give zero field at a shared neighbor. The maximality argument in \eqref{eq:aligned} selects an internal assignment on which the incoming coefficient and every forward field are simultaneously nonzero. In the chain control the corresponding set has only as many forward neighbors as sites, and an actual local conserved direction survives.

The finite-step nature of the result also matters. For $B=\epsilon B_1$ and $h=\epsilon h_1$ at fixed volume,
\[
 T_L=\id+\epsilon(B_1+h_1A)+O(\epsilon^2).
\]
The limiting generator itself provides a local conserved operator of the continuous-time problem. There is no assertion here of a lower bound on the nonzero singular values of the conservation equation uniform in $\epsilon$ or in the range. The Hamiltonian results of Refs.~\cite{chiba2,shiraishi} and the present finite-step theorem are therefore compatible.

Theorem~\ref{thm:circuit} gives a finite set of projective classes for \emph{all} commuting circuits at fixed admissible size, depth and range. For two-layer scalar weights, Corollary~\ref{cor:spectral} isolates the physical class. Spin reversal gives a second isolated class even at range zero. Along the full real vertical-coupling curve these are the only commuting classes for $L\ge2$. A classification for general positive ranges remains open here. These distinctions also delimit the conclusion for powers. The depth bound \eqref{eq:depthbound} applies to a common realization bound for infinitely many exponents, while the argument leaves open whether a specified isolated noninteger power is realizable.

Both results use the fixed spin space. Neither class is intended to cover arbitrary auxiliary-space contractions, and a twisted tetrahedron relation in another representation \cite{talalaev} does not by itself produce one of the deformations studied here. Our arguments also leave open the classification of exponentially decaying infinite-range charges and of general nonlocal operators.

Several recent results concern thermodynamic functions. Tu~\cite{tu} uses cyclotomic poles of a partially resummed series to study generic non-D-finiteness of the anisotropic pressure. Li, Li, Qi and Sun~\cite{li} report non-holonomicity of the isotropic high-temperature partition functions per site and distinguish them from the corresponding pressures. In a magnetic field, Luo and Tian~\cite{luotian} use droplet geometry to prove differential transcendence of the free energy in the coupling in dimensions $d\ge2$ for fixed nonzero dimensionless fields outside a countable exceptional set. Their field hypothesis does not cover zero field, where the spin-reversal symmetry used in Section~\ref{sec:weights} holds. Our local operator result imposes no differential equation on the pressure and does not exclude a closed expression for the free energy.
For the isotropic nearest-neighbor ferromagnet on $\Z^3$, Qiu~\cite[Theorem~1.1]{qiu} obtains the bounds $0.2164203058<K_c<0.2293910295$ on the zero-field critical coupling. Theorem~\ref{thm:main} applies at $K_x=K_y=K_z=K_c$ as well as on either side of the transition. Its proof uses only local conjugation and finite support, so it requires no estimate of $K_c$ and gives no bound on its location.

\clearpage
\appendix
\section{Odd-characteristic Clifford specialization}\label{app:arithmetic}
We give a second specialization argument for the translation-invariant conservation equation at eigenvalue one. Throughout this appendix a full-column minor means the determinant of an $(n_r-1)\times(n_r-1)$ submatrix of the \emph{reduced} matrix $\widetilde C_r$ in \eqref{eq:reduced}.

Let $k$ be a field of odd characteristic and let $\xi\in k$ satisfy $\xi^2=-1$. Then $\xi$ and $\xi^2-1=-2$ are units. The rational formulas \eqref{eq:rational} specialize to zero for both hyperbolic cosines and to nonzero elements for both hyperbolic sines. Thus the rational Pauli action specializes to a weighted permutation with the same pattern map \eqref{eq:M}. The labels still add in $\F_2$, whereas the amplitudes now lie in $k$. One may take the orbit sums as a formal basis over $k$, since collecting the finitely many output translates uses only addition. The proof of Corollary~\ref{cor:C} then shows that $\widetilde C_r(\xi)$ has full column rank over $k$. In particular, at least one full-column minor is nonzero.

For rational $w=a/b>1$ in lowest terms with $a,b>0$, choose an odd prime divisor $p$ of $a^2+b^2$. If one integer is even, the sum is odd and greater than one. Otherwise it is congruent to $2$ modulo $8$ and greater than two, so it cannot be a power of two. Coprimality implies $p\nmid ab$. Hence $\bar w=\bar a/\bar b$ in $\F_p$ satisfies $\bar w^2=-1$, and the evaluation denominators are units modulo $p$. A full-column minor nonzero after reduction is nonzero over $\Q$. This works for every $r$.

More generally, let $P\in\Z[z]$ be the primitive minimal polynomial of a real algebraic $w>1$. Suppose the nonzero integer
\[
 P(\ii)P(-\ii)=\operatorname{Res}(z^2+1,P)
\]
has an odd prime divisor $p$. Since $z^2+1$ is monic, the product formula reduces to $\overline P(\xi)\overline P(-\xi)=0$ in a splitting field over $\F_p$, where $\xi^2=-1$. Replacing $\xi$ by $-\xi$ if necessary, take $\overline P(\xi)=0$. This step is valid even if the leading coefficient of $P$ vanishes modulo $p$.

If $\widetilde C_r(w)$ had deficient column rank, every full-column minor would vanish there. Clear powers of $2,z,z^2-1$ in each minor to obtain an integer polynomial numerator $N(z)$. From $N(w)=0$ and primitivity, Gauss's lemma gives $P\mid N$ in $\Z[z]$. Thus $\overline N(\xi)=0$ for every such numerator. All cleared denominators remain units at $\xi$, which contradicts full column rank at the reduced Clifford point. This proves the criterion independently of the real-coupling argument.

\section*{Statements and Declarations}
\paragraph{AI use.} GPT-6.2 was used to assist in the exploration and checking of mathematical arguments, computational consistency checks, and manuscript preparation and revision.

\end{document}